# Suspended Judgement: Epistemic Neutrality & the Limits of Inferential Commitment

**Khashayar Irani**
**Birkbeck College, University of London**
**k.irani@mathematicallogic.com**

**Abstract**

This paper investigates suspended judgement as the rational result of the absence of both acceptance and rejection towards a proposition.[1] We argue that when neither position is adopted, suspended judgement characterises the resulting epistemic neutrality, provided that the proposition remains under rational consideration. This absence must be distinguished from the adoption of a third fundamental inferential position, since suspended judgement does not independently establish an affirmative or negative inferential commitment. We examine how this account remains compatible with hypothetical reasoning, in which propositions may be provisionally accepted or rejected without requiring belief or permanent commitment. Such provisional positions permit inquiry to proceed while judgement concerning its central proposition remains suspended. Furthermore, we distinguish the absence of warranted acceptance and rejection from pure inattention or failure to consider propositional content. By examining the relationship between inferential warrant, epistemic neutrality and provisional commitment, we defend suspended judgement as a derivative epistemic condition rather than an independent inferential position.

*Keywords: Suspended Judgement, Epistemic Neutrality, Inferential Commitment, Acceptance & Rejection, Inferential Warrant, Hypothetical Reasoning,*

The possibility of suspended judgement raises a fundamental philosophical question concerning the relationship between rational consideration and inferential commitment.[2] When an individual examines a proposition without accepting or rejecting it, does this neutrality constitute a distinct position towards its content, or does it arise from the absence of the two positions through which propositions acquire inferential significance? The question is important because rational inquiry frequently involves propositions whose correctness remains undetermined. A medical researcher investigating whether a particular environmental factor contributes to a disease may recognise the significance of the hypothesis while possessing insufficient grounds either to accept or reject it. The researcher however continues to investigate the question, distinguishing the proposition under examination from the evidence available for its assessment. Such circumstances suggest that rational consideration does not invariably require an affirmative or negative commitment towards its central proposition. Yet the absence of these commitments cannot automatically be identified with suspended judgement, since individuals may also fail to accept or reject propositions they have never encountered. We therefore propose that suspended judgement arises when a proposition remains under rational consideration while neither acceptance nor rejection is adopted towards it. This account requires distinguishing the positions through which propositions operate within inference from the epistemic condition characterising their unresolved assessment. Its philosophical significance lies in explaining how a proposition may remain an object of rational study without becoming the subject of a determinate inferential commitment. Establishing this distinction requires examining whether understanding propositional content already entails adopting a position towards it, or whether understanding provides only the possibility of subsequent inferential employment.

[1] The motivation for the present investigation arose from Khashayar Irani (2026a), where we introduced suspended judgement while examining the necessity of acceptance and rejection as two fundamental inferential positions. There, we argued that rational inquiry may continue without accepting or rejecting its central proposition, since other propositions may be provisionally employed within reasoning. This observation prompted the present independent investigation into the epistemic status of suspended judgement and whether it constitutes a third fundamental inferential position or a derivative condition of epistemic neutrality.

[2] For a detailed philosophical discussion of the concept of rationality, see Benjamin Kiesewetter & Alex Worsnip (2023), and the bibliographical references provided therein.

Understanding a proposition involves recognising what it expresses, whereas adopting an inferential position involves determining how its content is to be treated within reasoning.[3] These activities are connected, but their connection does not establish their equivalence. Consider a historian examining an unfamiliar claim that a particular diplomatic agreement was concluded before the outbreak of a conflict. The historian may understand the claim, identify the events to which it refers and recognise its possible implications for the interpretation of subsequent developments. Yet, understanding these implications does not establish that the agreement occurred at the proposed time, nor does it provide grounds for rejecting the claim. The historian can consequently possess an adequate understanding of the proposition while remaining undecided about its correctness. This distinction becomes especially important when recognising a possible consequence is confused with endorsing the premise from which that consequence would follow. An individual may understand that a proposed agreement, if concluded, would have altered the obligations of the participating states without accepting that the agreement was actually concluded. Recognising such a relationship concerns the intelligibility of the proposition and its possible inferential connections, whereas employing it as an established premise requires an additional position. The absence of that position need not indicate any deficiency in understanding. Indeed, withholding commitment may reflect an appreciation that comprehension does not itself provide sufficient warrant for acceptance or rejection.[4] Suspended judgement therefore

[3] In this work, understanding is defined as the comprehension of propositional content and the recognition of its possible conceptual and inferential relationships, without necessarily accepting or rejecting the proposition concerned. However, for a comprehensive philosophical study of the concept of understanding and its various epistemological interpretations, see Stephen Grimm (2025), and the bibliographical references provided therein.

[4] In our warrant-theoretic framework, warrant is understood as inferential entitlement, namely, the normative grounds that authorise a proposition to occupy a legitimate position within logical analysis. It must be distinguished from truth, belief, assertion and psychological conviction, since understanding or believing a

presupposes a distinction between the availability of propositional content for rational assessment and its actual employment through an inferential position. However, this distinction remains incomplete unless acceptance and rejection are themselves understood as independently significant positions rather than mutually exhaustive alternatives imposed upon every proposition considered.

Acceptance and rejection constitute distinguishable inferential positions because each determines a different manner in which propositional content may participate in rational assessment.[5] Acceptance establishes a positive commitment through which a proposition may function as a premise or supporting consideration within an argument. Rejection establishes a negative commitment through which a proposition may be opposed, excluded or challenged on appropriate grounds. Neither position should be identified with a psychological feeling of certainty or disbelief, since their philosophical significance concerns the rational employment of propositions rather than the intensity of personal conviction.[6] Suppose an accountant examines a financial statement indicating that an organisation has sufficient reserves to undertake a proposed investment. Accepting the reported figures permits their employment in assessing the investment, whereas rejecting those figures following the discovery of an accounting error prevents their continued use as reliable premises. Before completing the examination, however, the accountant may neither accept nor reject the figures. This

---

proposition does not necessarily establish its entitlement to inferential employment. Warrant governs the conditions under which propositions may legitimately be accepted or rejected and the inferential consequences arising from these positions. Acceptance represents positive inferential positioning, whereas rejection represents negative inferential positioning; neither is reducible to a psychological attitude or speech act. Warrant-theoretic analysis consequently examines how propositions acquire, preserve, transmit or lose inferential standing through relations of dependence, compatibility, incompatibility and exclusion. Accordingly, comprehension alone cannot warrant acceptance or rejection without the requisite inferential grounds. For a comprehensive formulation of warrant theory and its bilateral foundations, see Irani (2026b).

[5] Although the present analysis is not primarily concerned with technical formalisation, the notions of acceptance and rejection have been systematically characterised within a bilateral formal framework in our earlier work. In that framework, acceptance of a proposition $A$ is represented by $+A$, whereas rejection of $A$ is represented by $-A$. The signs $+$ and $-$ function as structural indicators of positive and negative polarity, respectively, without altering the propositional content itself. Importantly, these signs must be distinguished from the negation operator $\neg$, which operates upon propositional content rather than indicating an inferential position. The classical relationship between acceptance and rejection is mediated by negation, as expressed through $+A \leftrightarrow -(\neg A)$ and $-A \leftrightarrow +(\neg A)$. These relations permit reversible inferential transitions between opposite polarities while preserving their formal distinction. For a detailed and systematic formulation of this bilateral account, see Irani (2026c). Furthermore, while acceptance and rejection are formally represented by the positive sign $+$ and the negative sign $-$, respectively, it would be useful to introduce a corresponding indicator for suspended judgement. Accordingly, we propose the symbol $\circ$, such that $\circ A$ denotes suspended judgement concerning the proposition $A$. Unlike $+$ and $-$, however, $\circ$ does not represent a third fundamental inferential polarity but indicates the derivative epistemic condition in which $A$ remains under rational consideration without being either accepted or rejected. We introduce this notation for future reference and possible formal development.

[6] For a broader examination of logical inferentialism, particularly the relationship between the inferential roles of logical expressions, the justification of logical principles and the philosophical challenges confronting classical logic, see Irani (2025). The present analysis develops a related question concerning the epistemic conditions under which propositional content may be accepted, rejected or maintained under rational consideration without determinate inferential commitment.

intermediate condition demonstrates why non-acceptance cannot be equated with rejection. Failure to accept a proposition does not establish an inferential commitment against it, just as failure to reject it does not establish a positive commitment in its favour. The distinction also prevents rejection from being confused with accepting a proposition whose content expresses the opposite claim. Although such positions may possess systematic inferential relationships, adopting a negative position towards a proposition and employing a different, negatively formulated proposition remain conceptually distinguishable activities. Acceptance and rejection thus provide two fundamental kinds of inferential position without requiring that every proposition be assigned one whenever it is considered. Their independence makes it possible to investigate the absence of both positions without introducing a further fundamental inferential category.

The absence of acceptance and rejection becomes philosophically significant when the proposition concerned remains an object of rational assessment. If an individual understands a claim, recognises the question of its correctness and refrains from adopting either inferential position, the resulting condition may be characterised as suspended judgement. This characterisation is not established purely by defining suspension as the absence of commitment. Rather, it follows from considering what remains unresolved when neither positive nor negative inferential treatment has been adopted. Suppose a committee is examining whether an existing public building should be replaced because of possible structural deterioration. Preliminary inspections indicate that further investigation is necessary, but they neither establish the existence of a serious defect nor demonstrate its absence. The committee may therefore continue considering the proposition that the building requires replacement without treating that proposition as established or excluded. Its judgement remains suspended because the question is active within deliberation while neither inferential position has been adopted towards the proposed conclusion. Importantly, this neutrality does not imply that the committee lacks reasons for investigating the matter. The preliminary findings may warrant further examination even though they do not warrant acceptance or rejection of the central proposition. Suspended judgement is therefore compatible with a rationally structured inquiry whose unresolved object remains determinate. The relevant absence concerns the inferential positions adopted towards that particular proposition, not the disappearance of rational standards governing its consideration. Consequently, suspension can be understood as a derivative condition arising from the relationship between continued assessment and the non-adoption of either fundamental position. Yet this account must explain why identical non-adoption in circumstances where no assessment occurs does not possess the same epistemic significance.

The distinction between suspended judgement and inattention reveals why the mere absence of acceptance and rejection is insufficient to establish epistemic neutrality in the relevant philosophical sense. An individual who has never encountered a proposition cannot ordinarily be described as having suspended judgement concerning it simply because neither position has been adopted. Consider a traveller who has no knowledge of a proposed alteration to the timetable of a railway service in another country. The traveller neither accepts nor rejects the proposition that the timetable will change, but this absence reflects unfamiliarity with the question rather than a rational response to its unresolved status. By contrast, a passenger examining conflicting announcements concerning a forthcoming timetable revision may understand the competing information and deliberately refrain from reaching a judgement until reliable confirmation becomes available. Both individuals lack acceptance and rejection towards the proposition, yet only the latter maintains it as an object of rational consideration. The difference does not require an additional affirmative or negative inferential commitment. Instead, it concerns whether the proposition occupies a determinate place within an ongoing assessment. Nor must suspended judgement involve a conscious decision repeatedly to withhold belief. Someone may retain an unresolved question while attending to other matters, provided that the question remains part of an established rational inquiry rather than having been abandoned through simple forgetfulness. Suspension is therefore neither equivalent to uninterrupted psychological attention nor reducible to a particular feeling of uncertainty. It characterises the epistemic condition of a proposition whose assessment remains open without the adoption of either fundamental inferential position. Having distinguished this condition from inattention, we must determine what role inferential warrant plays in explaining when such neutrality is rationally appropriate.

Warrant concerns the grounds upon which propositions may be accepted, rejected or employed within reasoning, and its relationship with suspended judgement requires distinguishing two importantly different absences. The absence of warrant for acceptance and rejection does not entail that neither position has actually been adopted. The distinction between the actual adoption of an inferential position and the warrant for its adoption has an important philosophical foundation in Michael Dummett's (1973) account of meaning, which distinguishes the justificatory grounds for asserting a proposition from the inferential consequences arising from its acceptance.[7] In particular, Dummett identifies “what counts as an acceptable ground for asserting it” as an essential aspect of the appropriate use of an assertoric sentence. His analysis establishes a significant relationship between inferential entitlement and rational commitment, since the grounds justifying the adoption of a proposition must be distinguished from the consequences arising from that adoption. Although Dummett's account primarily concerns assertion and acceptance, the present bilateral framework extends this justificatory perspective to rejection as an independent inferential position. Consequently, the distinction between warrant and actual commitment applies equally to positive and negative inferential positions. This extension is particularly relevant to suspended judgement, since the absence of sufficient grounds for accepting or rejecting a proposition must not be confused with the actual non-adoption of either position, a distinction that becomes clearer when the two forms of absence are examined independently. Individuals sometimes accept claims on insufficient evidence or reject conclusions because of prejudice, impatience or misunderstanding. Such commitments remain actual inferential positions even when their adoption is unwarranted. Conversely, an individual may refrain from accepting or rejecting a proposition despite possessing grounds sufficient to warrant one of those positions. Suspended judgement must therefore be characterised initially through the actual absence of both commitments under rational consideration, while the question of whether that suspension is warranted requires an independent assessment. Consider an employment tribunal examining an allegation supported by incomplete documentary evidence. The available records may establish that a disputed meeting occurred without establishing the particular conduct alleged during it. Where the evidence warrants neither accepting nor rejecting the allegation, withholding judgement prevents the tribunal from treating an unsupported conclusion as established. The suspension is warranted because the available grounds do not support either determinate position, not because the proposition lacks a truth value or because the tribunal experiences uncertainty.[8] Furthermore, the absence of warrant for rejection must not be interpreted as warrant for acceptance, since this would eliminate the distinction between failing to establish a claim and establishing its correctness. The normative significance of suspension thus depends upon the relationship between the available grounds and the positions that could rationally be adopted. This distinction also shows why epistemic neutrality is not necessarily rational purely because it occurs since its warrant depends upon whether continued non-commitment appropriately reflects the evidential circumstances of the inquiry.

[7] See Dummett (1973) Page: 396.

The distinction between the actual adoption of an inferential position and the grounds warranting its adoption can be further clarified by considering the relationship between normative reasons and rational assessment. In his paper *Rationality and Responding to Normative Reasons*, Mohamad Hadi Safaei (2024) challenges the view that rationality can be explained exclusively through correct responsiveness to normative reasons. Examining the relationship between practical reasons and rational judgement, he maintains that “The main premise of my argument is that the possession of a normative reason for action does not guarantee that there is available evidence for being subject to that reason.”[9] Safaei's argument distinguishes the possession of normative reasons from the availability of evidence through which those reasons may be recognised. Although his investigation concerns practical rationality rather than suspended judgement, this distinction provides a useful point of comparison with the present enquiry. In particular, the actual absence of acceptance and rejection towards a proposition must be distinguished from the absence of warrant for adopting either position. The former concerns whether an inferential commitment has been undertaken, whereas the latter concerns whether such a commitment would be rationally warranted. As a result, suspended judgement cannot be assessed simply through the absence of acceptance and rejection, since its rational appropriateness depends upon the grounds available within the relevant inquiry. This comparison does not imply that Safaei advances an account of suspended judgement; rather, it illustrates why the normative assessment of epistemic neutrality must be distinguished from its characterisation as a condition in which neither fundamental inferential position has been adopted.

---

[8] Suspended judgement must be distinguished from the rejection of the classical principle of bivalence, according to which every proposition is either true or false. The absence of acceptance and rejection towards a proposition does not entail the absence of its determinate truth value, since the epistemic positions adopted towards propositional content must be distinguished from the truth conditions of that content. Therefore, an individual may suspend judgement concerning A without denying that A is either true or false. Nor does such suspension introduce a third truth value alongside truth and falsity. Rather, it characterises the epistemic condition in which neither positive nor negative inferential commitment has been adopted towards A while its correctness remains under rational consideration. Thus, suspended judgement is compatible with classical bivalence without requiring that the reasoner possess sufficient warrant to determine which truth value obtains.

[9] Safaei (2024) Page: 456

Epistemic neutrality describes the condition in which neither acceptance nor rejection has been adopted towards a proposition remaining under rational consideration. Its derivative character follows from the fact that it does not independently determine an affirmative or negative manner of employing that proposition within an inference. An objection might arise here that is, if suspended judgement can be warranted, maintained and revised, surely it must constitute a third fundamental inferential position. This inference, however, overlooks the distinction between possessing normative significance and functioning as an independent inferential commitment. A condition may be rationally assessable without introducing an additional fundamental position through which propositional content operates as a premise or object of rejection. For example, an electoral analyst considering whether a particular candidate will win an election may refrain from adopting either conclusion because the available polling evidence remains inconclusive. The analyst's neutrality can be rationally defended, but that defence does not transform the unresolved electoral proposition into an accepted premise or a rejected claim. What is warranted is the continued withholding of determinate commitment, rather than a third inferential treatment of the proposition equivalent in standing to acceptance or rejection. The analyst may accept that the evidence is inconclusive, but accepting this distinct proposition must not be confused with accepting, rejecting or otherwise assigning a fundamental inferential position to the electoral prediction itself. The distinction is essential because propositions about the grounds of an inquiry may be accepted while the proposition under investigation remains unresolved. Epistemic neutrality therefore possesses a normative character without acquiring the independent inferential function attributed to the two fundamental positions. Its compatibility with ongoing reasoning becomes clearer when hypothetical investigation is examined, since inquiry may require provisional commitments without settling the proposition whose correctness remains at issue.

Hypothetical reasoning permits the provisional acceptance of propositions without requiring their acceptance as established truths outside the relevant inquiry. This distinction explains how reasoning may proceed while judgement concerning its central question remains suspended. Imagine a coastal authority investigating whether a proposed flood barrier would adequately protect a residential district against unusually severe weather. Engineers may provisionally accept the assumption that a particular level of flooding will occur and examine the consequences for the proposed design. Such acceptance gives the assumed proposition an operative inferential role within the investigation, although the engineers need not believe that the predicted flooding will actually occur. Their commitment concerns the treatment of the proposition within a specified hypothetical context rather than its unrestricted acceptance as a factual prediction. This restricted character is important because the conclusions reached under the assumption must remain dependent upon it unless further grounds warrant their independent acceptance. Purely imagining a severe flood would not itself constitute provisional acceptance; the assumption acquires inferential significance when it is employed systematically to determine consequences. Meanwhile, judgement concerning the likelihood of the predicted event may remain suspended. The apparent tension between acceptance and neutrality disappears once the scope of the provisional position is distinguished from the settled assessment of the proposition. The same content may be employed under a hypothetical assumption without thus becoming an established premise in the wider inquiry.[10] Such reasoning does not introduce a third fundamental position, since its operative commitments remain intelligible through acceptance restricted by context. The possibility of provisional acceptance also prepares the ground for examining provisional rejection, where an inquiry may exclude particular possibilities without requiring a comprehensive negative judgement concerning its unresolved central question.

Provisional rejection introduces a different inferential function because it concerns the exclusion or opposition of propositions within the conditions governing a particular investigation. Consider an agricultural researcher evaluating several proposed methods for reducing water consumption during a prolonged drought. One experimental method initially appears promising, but subsequent calculations indicate that its implementation would require more water than the available supply permits. The researcher may reject the proposition that this method satisfies the project's resource requirements, provided that the calculations and relevant constraints supply adequate warrant. This rejection need not involve disbelief in every possible application of the method, nor does it establish that an alternative proposal will succeed. Its inferential scope is restricted to the conditions under which the method has been assessed. If those conditions change, the grounds for rejection may require reconsideration. Provisional rejection must nevertheless be distinguished from purely declining to adopt an assumption. The researcher who has not yet examined a proposal has not thus rejected it, whereas excluding it following the identification of a relevant incompatibility constitutes a negative inferential position. This distinction matters for suspended judgement because rejection of one subsidiary proposition does not automatically resolve the central question. The researcher may reject the suitability of a particular method while remaining undecided about which approach, if any, will achieve the desired reduction in water consumption. Thus, the same inquiry can contain warranted negative commitments alongside epistemic neutrality concerning its principal conclusion. Provisional rejection, like provisional acceptance, demonstrates that inferential employment is sensitive to context and warrant rather than dependent upon permanent psychological conviction. Its operation also raises the broader objection that sustained rational neutrality may itself amount to an active inferential position.

---

[10] Provisional acceptance and rejection must be distinguished from the unrestricted adoption of inferential positions. Within hypothetical reasoning, a proposition $A$ may be provisionally accepted or rejected for the purpose of examining its inferential consequences under specified assumptions or conditions. Such employment does not entail that $+A$ or $-A$ has been adopted as a settled position towards $A$ outside the relevant hypothetical context. The inferential consequences obtained remain dependent upon the assumptions and restrictions governing their derivation unless independent warrant justifies their adoption beyond that context. Accordingly, an individual may employ $A$ provisionally within an argument while maintaining suspended judgement, $\circ A$, concerning its correctness in the wider inquiry. This distinction preserves the inferential significance of provisional commitments without confusing their restricted employment with the resolution of suspended judgement.

The strongest objection to the derivative account maintains that suspended judgement is not purely the absence of acceptance and rejection but a positive rational achievement requiring its own distinctive commitment. An individual may actively examine evidence, resist premature conclusions and maintain an unresolved question despite pressures to decide. These activities appear to distinguish suspension from passive non-commitment and might suggest that withholding judgement constitutes a third position with independent normative requirements. Consider a journalist investigating allegations concerning the misuse of charitable funds. The journalist may undertake extensive verification, compare documentary records and resist publishing an accusation before the evidence is sufficient. Such conduct plainly involves rational activity rather than indifference. But the activity of investigating must be distinguished from the inferential position adopted towards the allegation itself. The journalist may accept verified records, reject unreliable testimony and recognise that publication would presently exceed the available warrant, without accepting or rejecting the central allegation. The positive commitments involved concern the evidence and the standards of investigation, not a third fundamental inferential treatment of the unresolved proposition. A related objection claims that an individual can fail to accept or reject a proposition while yet declining to suspend judgement actively. This objection is persuasive against any account identifying suspension with non-commitment alone, but it does not undermine an account requiring continued rational consideration. Indeed, it reinforces the necessity of distinguishing an epistemic condition from the mere absence of psychological attitudes. What remains to be explained is whether continued rational consideration provides sufficiently determinate conditions for identifying suspension without transforming it into an additional inferential position.

The resolution of these objections depends upon distinguishing the conditions under which suspended judgement obtains from the activities through which an individual maintains or revises it. Three considerations are decisive namely, the proposition must remain an identifiable object of rational assessment; neither acceptance nor rejection must have been adopted towards it in the relevant settled inquiry; and the resulting neutrality must not be confused with the provisional employment of propositions for restricted inferential purposes. These conditions explain why suspension differs from ignorance without requiring a third fundamental commitment. Consider a conservation committee assessing whether a damaged historical manuscript can safely undergo restoration. Specialists may accept established findings concerning the manuscript's materials, reject a proposed chemical treatment because of demonstrated risks and provisionally investigate the consequences of alternative procedures. Yet the committee may remain undecided about whether restoration should proceed until further testing has been completed. Its continued inquiry is neither empty of inferential positions nor committed to a determinate answer concerning the central proposal. The absence of acceptance and rejection towards that proposal constitutes suspended judgement because the question remains under rational consideration. Whether the suspension is warranted depends upon the available grounds because insufficient evidence may warrant withholding commitment, whereas decisive findings could make continued neutrality unwarranted. The possibility of such revision does not confer an independent inferential role upon suspension. Rather, it demonstrates that epistemic neutrality remains responsive to the same normative standards that govern the adoption of positive and negative positions. The committee can therefore continue employing propositions inferentially while withholding a settled position towards the question whose resolution motivates its investigation.

To conclude, this manuscript has defended suspended judgement as a derivative epistemic condition arising when a proposition remains under rational consideration without being either accepted or rejected. Its central argument rests upon distinguishing understanding propositional content from adopting an inferential position towards it. Comprehension permits recognition of possible consequences without establishing entitlement to employ a proposition as an accepted premise or to reject it. Within the bilateral framework, $+A$ represents acceptance and $-A$ rejection, whereas $\circ A$ indicates the assessment of $A$ in the absence of either settled commitment. The proposed notation does not introduce a third fundamental inferential polarity, since suspension supplies neither an independent affirmative nor a negative manner of employing propositional content. Nor should the absence of acceptance be confused with rejection, or the absence of rejection with acceptance. We have further distinguished suspended judgement from ignorance, inattention and mere failure to consider a proposition because genuine suspension requires an identifiable question that remains within rational inquiry, although uninterrupted conscious attention is unnecessary. Equally important is the distinction between actual commitments and the warrant governing their adoption. A person may accept or reject without sufficient warrant, or suspend judgement despite possessing adequate grounds for a determinate position. Suspension is therefore not automatically justified by its occurrence; its rational appropriateness depends upon the available reasons. This account preserves the distinction between epistemic neutrality and truth conditions namely, $\circ A$ neither denies classical bivalence nor assigns a third truth value to $A$, but registers an unresolved epistemic assessment within a determinate propositional domain.

The examination of hypothetical reasoning has also shown that suspended judgement need not interrupt inferential activity. Propositions may be provisionally accepted or rejected within investigative contexts, with their consequences remaining dependent upon the assumptions and restrictions authorising their employment. Such restricted commitments do not become settled positions in the wider inquiry, and rejection of a subsidiary proposal need not resolve its central question. Accordingly, the objection that active investigation or warranted withholding constitutes a third inferential position fails to distinguish the rational activities surrounding suspension from the inferential status of the proposition under examination. Our analysis identifies three conditions for suspension i.e. the proposition remains an identifiable object of assessment; neither fundamental position is adopted towards it in the settled inquiry; and provisional inferential employment is not mistaken for unrestricted commitment. These conditions establish how epistemic neutrality can be normatively assessed and revised without becoming an additional fundamental polarity. A number of important research avenues follow. First, the proposed ○ notation invites a formal treatment specifying its relationship to signed formulae, inferential rules and structural restrictions without treating suspension as an independent logical connective. Second, the dynamics of warrant acquisition and revision merit investigation, the circumstances under which continued suspension becomes irrational. Third, contextual models could clarify how provisional assumptions are introduced, discharged and prevented from transferring between inquiries. Fourth, comparative work could examine suspended judgement in nonclassical logics while preserving the distinction between epistemic status and semantic value. Finally, applications to collective deliberation and evidential disagreement could test the framework's explanatory reach.